\documentclass[aps,pra,twocolumn,superscriptaddress,nofootinbib,longbibliography]{revtex4-2}

\usepackage{amsmath,amssymb}
\usepackage{graphicx}
\usepackage{booktabs}
\usepackage{braket}
\usepackage{xcolor}
\usepackage[colorlinks=true,linkcolor=blue!60!black,citecolor=blue!60!black,urlcolor=blue!60!black]{hyperref}
\usepackage{orcidlink}

\newcommand{\dm}{\Delta m^2}
\newcommand{\Da}{\Delta_\alpha}
\newcommand{\rmd}{\mathrm{d}}

\begin{document}

\title{Two-flavor neutrino oscillations in space-fractional quantum mechanics}

\author{Mohammad Umar\,\orcidlink{0000-0002-7469-7125}}
\email{mohd.umar@opc.iitd.ac.in; aliphysics110@gmail.com}
\affiliation{Optics and Photonics Centre, Indian Institute of Technology Delhi, New Delhi 110016, India}

\author{Paulo Vargas Moniz\,\orcidlink{0000-0001-7170-8952}}
\email{pmoniz@ubi.pt}
\affiliation{Departamento de F\'isica, Centro de Matem\'atica e Aplica\c{c}\~oes (CMA-UBI), Universidade da Beira Interior, Rua Marqu\^es d'\'Avila e Bolama, 6200-001 Covilh\~a, Portugal}


\begin{abstract}
We formulate two-flavor vacuum neutrino oscillations in space-fractional quantum mechanics, in which the Laplacian of the Schr\"odinger equation is replaced by Laskin's quantum Riesz derivative of L\'evy index $1<\alpha\le2$. Since neutrinos are ultrarelativistic, Laskin's equation must first be completed relativistically, and this completion determines the physics. A universal Riesz kinetic operator with a fixed momentum scale makes even massless states propagate at energy-dependent speed and is excluded by the SN1987A neutrino burst unless $2-\alpha\lesssim3\times10^{-12}$. Requiring the correct rest energy, luminal massless states, and Laskin's equation as the non-relativistic limit singles out, within the class of two-term homogeneous dispersion relations, $E^\alpha=(mc^2)^\alpha+(pc)^\alpha$, which fixes Laskin's coefficient as $D_\alpha=m^{1-\alpha}c^{2-\alpha}/\alpha$. The oscillation phase then becomes $\Phi_\alpha=\Delta_\alpha L/(\alpha\hbar cE^{\alpha-1})$, scaling as $L/E^{\alpha-1}$ instead of $L/E$, where $\Delta_\alpha=(m_2c^2)^\alpha-(m_1c^2)^\alpha$ is a fractional mass splitting; we derive it independently in the equal-momentum and equal-energy pictures. The evolution remains unitary, Majorana phases remain unobservable, and the ratio of coherence to oscillation length is enhanced by $1/(\alpha-1)$. The model confines the energy exponent of the phase to $[-1,0)$, imposes a common exponent on all splittings, and ties the oscillation frequencies to the absolute neutrino masses. A scaling test on published determinations of $\Delta m^2_{32}$ by Daya Bay, T2K, NOvA, and IceCube DeepCore, spanning 3\,MeV to 26\,GeV, yields $\alpha>1.995$ at $95\%$ credibility. Within this range the minimal neutrino-mass sum inferred from oscillations falls from $0.059$ to $0.055$\,eV, giving the testable prediction $\sum m_\nu\ge0.055$\,eV in normal ordering, to be confronted with DESI and future cosmological limits.
\end{abstract}

\maketitle

\section{Introduction}
\label{sec:intro}

The well-celebrated phenomenon of neutrino oscillation is conventionally framed within standard quantum mechanics (QM), where the Hamiltonian is required to be Hermitian, $H^\dagger=H$, to ensure real energy eigenvalues and unitary time evolution~\cite{GiuntiKim,PDG2024}. Neutrinos are produced and detected as flavor eigenstates, which are coherent superpositions of mass eigenstates; the relative phases accumulated by the mass eigenstates during propagation produce a flavor conversion probability that oscillates with $\dm L/E$, where $\dm$ is the difference of the squared masses, $L$ the baseline, and $E$ the energy. This picture has been confirmed with reactor, accelerator, atmospheric, and solar neutrinos, over baselines from about a kilometer to the diameter of the Earth and energies from MeV to tens of GeV. Its remarkable consistency over so many orders of magnitude makes neutrino oscillation a uniquely sensitive interferometer for departures from standard quantum dynamics, such as violations of Lorentz invariance~\cite{KosteleckyMewes2004}, non-standard energy dependence of the oscillation phase~\cite{Fogli1999}, and non-Hermitian evolution~\cite{Ohlsson2016,Ohlsson2021}.

The requirement of Hermiticity was itself relaxed in 1998, when Bender and Boettcher~\cite{Bender1998} introduced $\mathcal{PT}$-symmetric quantum mechanics~\cite{Bender1999}. Its key idea is to replace Hermiticity by the weaker condition of invariance under combined space--time reflection, $[\mathcal{PT},H]=0$, where $\mathcal{P}$ denotes parity and $\mathcal{T}$ time reversal. Neutrino oscillations have been explored within this framework of non-Hermitian quantum mechanics (NHQM)~\cite{Ohlsson2016,Ohlsson2021}.

Following the extension of Hermitian QM to its non-Hermitian counterpart, another important generalization emerged through the path-integral formalism, giving rise to fractional quantum mechanics (FQM). In the conventional path-integral formulation of QM~\cite{Feynman}, the integral runs over Brownian trajectories, random processes governed by a Gaussian distribution, which leads naturally to the Schr\"odinger equation. Brownian motion is, however, only a special case of a broader class of random processes, the L\'evy $\alpha$-stable processes. These are non-Gaussian and are characterized by the L\'evy index $0<\alpha\le2$; for $\alpha=2$ the L\'evy process reduces to Brownian motion. Building on this idea, Laskin evaluated path integrals over L\'evy trajectories~\cite{Laskin2000a,Laskin2000b,Laskin2002} and obtained the fractional Schr\"odinger equation, the cornerstone of space-fractional quantum mechanics (SFQM). In SFQM the kinetic energy $p^2/2m$ is replaced by $D_\alpha|p|^\alpha$, which is implemented in position space by the quantum Riesz fractional derivative~\cite{Laskin2002,Podlubny,Kilbas,Bayin2016}; the L\'evy index then lies in the range $1<\alpha\le2$, and standard QM is recovered for $\alpha=2$. Subsequently, Naber~\cite{Naber2004} introduced a time-fractional Schr\"odinger equation, later revisited in Refs.~\cite{Achar2013,Laskin2017}, in which the time derivative is replaced by a Caputo derivative, and Wang and Xu~\cite{WangXu2007} combined both modifications into a space--time fractional Schr\"odinger equation. Physically, the Riesz derivative is a nonlocal operator in space: the particle can perform long jumps (L\'evy flights) whose length distribution has power-law tails, so that the kinetic term couples distant regions of the wave function.

FQM has gained substantial prominence and continues to be investigated by many groups~\cite{DongXu2007,Hasan2018a,Hasan2018b,Kirichenko2018,ElNabulsi2019,Medina2019,Hasan2020,Singh2023,Umar2025}. Fractional methods are employed in optics~\cite{Zhang2015,Longhi2015,Zhang2016,Zhang2017,Yao2018}, plasma physics~\cite{Faridi2021,Abdelwahed2022}, quantum field theory~\cite{Herrmann2008,Tarasov2014,Calcagni2021}, and astrophysics and cosmology~\cite{ElNabulsi2012,ElNabulsi2013a,ElNabulsi2013b,ElNabulsi2015,ElNabulsi2017a,ElNabulsi2017b,Moniz2020,Jalalzadeh2021,ElNabulsi2021,Landim2021,Rasouli2022,Jalalzadeh2022,Micolta2023,Costa2023,Rasouli2024,Trivedi2024,daSilva2025,Canedo2025,Jalalzadeh2025}. The fractional Schr\"odinger equation has been emulated with light in optical cavities~\cite{Longhi2015,Zhang2015} and has recently been realized experimentally in the temporal domain~\cite{Liu2023}, so that fractional quantum dynamics is no longer a purely formal construction. In quantum field theory and quantum gravity, nonlocal kinetic operators of fractional order arise naturally in multifractional and nonlocal approaches to spacetime~\cite{Calcagni2021}. In quantum cosmology, the Riesz fractional derivative has been incorporated into the Wheeler--DeWitt equation~\cite{Moniz2020,Rasouli2021,Jalalzadeh2022,Canedo2025}, with consequences for black-hole thermodynamics~\cite{Jalalzadeh2021,Jalalzadeh2025}, and fractional calculus has been used to construct models of dark energy~\cite{Trivedi2024,Bidlan2025} and to formulate the gravitational field equations of $n$-dimensional fractional cosmology~\cite{Rasouli2026}. The interplay between the two prominent extensions of standard QM, NHQM and SFQM, has also been reported~\cite{Hasan2018a,Umar2025}. Since neutrino oscillations have already been investigated within NHQM~\cite{Ohlsson2016,Ohlsson2021}, a compelling direction is to ask how they behave when the kinetic dynamics itself is fractional.

There are several reasons why this question is important. First, oscillations are an interference effect between states whose energies differ by a tiny fraction, $\sim\dm/E^2\sim10^{-21}$ for GeV neutrinos, so they amplify minute modifications of the energy--momentum relation into order-one effects over macroscopic baselines. A fractional kinetic operator is precisely such a modification. Second, neutrino experiments now cover about four decades in energy at the first oscillation extremum, and precise spectral measurements at a single baseline are becoming available. This makes them well suited to test the specific energy dependence predicted by fractional dynamics. Third, oscillation data are the main input for the lower limit on the sum of neutrino masses, which is currently in tension with cosmological upper limits~\cite{DESI2025}. Any modification of the relation between oscillation frequencies and masses therefore has immediate phenomenological relevance. Finally, a fractional extension of the oscillation formalism provides a clean test bed in which the consequences of L\'evy-type nonlocality can be confronted with high-precision data, something rarely possible for fractional quantum systems.

Fractional calculus has been applied to neutrinos only recently, and in different settings. A Caputo time derivative has been used to describe anomalous oscillation cycles~\cite{Aydiner2023}, and fractional memory kernels have been derived for neutrino decoherence in turbulent supernova matter~\cite{Bao2026}. To the best of our knowledge, neutrino oscillations have not been studied within space-fractional quantum mechanics, that is, with Laskin's Riesz kinetic operator. The present work is the first such study. The task is not straightforward, because Laskin's equation is non-relativistic while oscillating neutrinos are ultrarelativistic. Since oscillation phases arise from tiny differences between the energies of relativistic mass eigenstates, the predictions depend entirely on how SFQM is completed relativistically, and an inconsistent completion can produce spurious effects much larger than any oscillation signal.

Our main results are as follows. We show that the naive relativistic completion, a universal Riesz kinetic operator carrying a fixed momentum scale, modifies the dispersion of massless particles and is excluded by neutrino time-of-flight data from SN1987A at the level $2-\alpha\lesssim3\times10^{-12}$. We then show that three physical requirements, namely the correct rest energy, luminal massless states, and Laskin's equation as the non-relativistic limit, single out the dispersion relation $E^\alpha=(mc^2)^\alpha+(pc)^\alpha$ within the class of two-term homogeneous relations. The same relation has been proposed previously in a different context~\cite{Wang2018}; our construction rests only on Laskin's equation and on the experimental requirement of luminal propagation. With this completion we derive the oscillation phase $\Phi_\alpha=\Da L/(\alpha\hbar cE^{\alpha-1})$, governed by a fractional mass splitting $\Da$ of dimension energy$^\alpha$, so that no new dimensionful constant is required. The evolution is unitary, the phase scales as $L/E^{\alpha-1}$, and Majorana phases cancel in all flavor-oscillation probabilities. We show that this is more than a relabeling of the phenomenological energy exponent of the phase. The model restricts that exponent to $[-1,0)$, imposes it on all mass splittings, ties the coefficient to the absolute masses, and fixes the group velocities and coherence length. A multi-energy scaling test on published data yields $\alpha>1.995$, and within the allowed range the minimal neutrino-mass sum inferred from oscillations is lowered by up to $6\%$.

The paper is organized as follows. Section~\ref{sec:SFQM} reviews Laskin's equation and discusses its relativistic completion. Section~\ref{sec:prob} derives the oscillation probabilities and their physical consequences. Section~\ref{sec:results} presents numerical results for a DUNE-like configuration, and Sec.~\ref{sec:bounds} confronts the model with data. Section~\ref{sec:disc} discusses the broader implications and Sec.~\ref{sec:conc} concludes.

\section{Space-fractional quantum mechanics}
\label{sec:SFQM}

\subsection{Laskin's equation and the dimension of $D_\alpha$}

In one dimension the space-fractional Schr\"odinger equation reads~\cite{Laskin2000b,Laskin2002}
\begin{equation}
i\hbar\frac{\partial\psi(x,t)}{\partial t}=D_\alpha(-\hbar^2\Delta)^{\alpha/2}\psi(x,t)+V(x)\psi(x,t),
\label{eq__FSE}
\end{equation}
with $1<\alpha\le2$, where the quantum Riesz derivative is defined through its action in momentum space,
\begin{equation}
(-\hbar^2\Delta)^{\alpha/2}\psi(x,t)=\frac{1}{2\pi\hbar}\int_{-\infty}^{\infty}\!\rmd p\;e^{ipx/\hbar}\,|p|^\alpha\,\phi(p,t),
\label{eq__Riesz}
\end{equation}
and $\phi(p,t)=\int\rmd x\,e^{-ipx/\hbar}\psi(x,t)$. A plane wave $e^{i(px-Et)/\hbar}$ therefore obeys the fractional dispersion relation $E=D_\alpha|p|^\alpha$. Since $|p|^\alpha$ has the dimension of momentum$^\alpha$, the generalized diffusion coefficient has the dimension
\begin{equation}
[D_\alpha]=\text{energy}^{1-\alpha}\,\text{length}^\alpha\,\text{time}^{-\alpha},
\label{eq__Dunits}
\end{equation}
i.e., erg$^{1-\alpha}$\,cm$^\alpha$\,s$^{-\alpha}$ in CGS units~\cite{Laskin2002}; for $\alpha=2$, $D_2=1/2m$. The Riesz operator is self-adjoint, so the evolution generated by Eq.~(\ref{eq__FSE}) is unitary for real $V$. Equation~(\ref{eq__FSE}), however, contains neither the rest energy nor any relation between $D_\alpha$ and the particle mass. Both are indispensable for neutrinos, whose oscillations are a relativistic interference effect between states of different mass at energies $E\gg mc^2$. We therefore examine two relativistic completions.

\subsection{Naive completion: a universal Riesz kinetic operator}
\label{sec:naive}

The most direct generalization replaces $-\hbar^2\Delta$ in the Klein--Gordon equation by the Riesz operator and introduces a momentum scale $p_\star$ to fix the dimensions,
\begin{equation}
-\hbar^2\partial_t^2\psi=c^2p_\star^{2-\alpha}(-\hbar^2\Delta)^{\alpha/2}\psi+m^2c^4\psi ,
\label{eq__naiveKG}
\end{equation}
which yields the dispersion relation $E^2=E_\star^{2-\alpha}(c|p|)^\alpha+m^2c^4$ with $E_\star\equiv p_\star c$. Its non-relativistic limit reproduces Eq.~(\ref{eq__FSE}) with $D_\alpha=p_\star^{2-\alpha}/2m$. However, Eq.~(\ref{eq__naiveKG}) also changes the dispersion of massless particles, $E=E_\star^{1-\alpha/2}(c|p|)^{\alpha/2}$, whose group velocity becomes
\begin{equation}
\frac{v_g}{c}=\frac{\alpha}{2}\left(\frac{E}{E_\star}\right)^{-(2-\alpha)/\alpha}\simeq1-\frac{2-\alpha}{2}\left(1+\ln\frac{E}{E_\star}\right).
\label{eq__vnaive}
\end{equation}
Ultrarelativistic neutrinos would then travel at energy-dependent speeds. The scale $E_\star$ can be tuned so that $v_g=c$ at one energy, but not at all energies. The SN1987A neutrinos, with energies between about $7.5$ and $36$\,MeV, arrived within about $13$\,s after traveling for about $1.68\times10^5$ years~\cite{Hirata1987,Bionta1987}. The velocity spread implied by Eq.~(\ref{eq__vnaive}), $\Delta v_g/c\simeq\frac{1}{2}(2-\alpha)\ln(36/7.5)$, must therefore not produce an arrival-time dispersion larger than $13$\,s, which requires
\begin{equation}
2-\alpha\lesssim3\times10^{-12}.
\label{eq__SNbound}
\end{equation}
This estimate is conservative, since it ignores the intrinsic duration of the emission, and the absolute bound $|v/c-1|<2\times10^{-9}$ obtained from the arrival of the neutrinos relative to light~\cite{Longo1987} further constrains $E_\star$. Equation~(\ref{eq__SNbound}) renders any oscillation signature of the naive completion unobservable. A viable relativistic SFQM for neutrinos must therefore leave massless states luminal.

\subsection{Luminal completion and the fractional dispersion relation}
\label{sec:FR}

The lesson of Sec.~\ref{sec:naive} can be turned into a construction principle. We look for a dispersion relation $E(p)$ for a particle of mass $m$ that satisfies three physical requirements: (R1) the rest energy is $E(0)=mc^2$; (R2) massless states are luminal, $E=pc$ for $m=0$, as demanded by the time-of-flight constraints of Sec.~\ref{sec:naive}; and (R3) the non-relativistic limit reproduces Laskin's kinetic energy $D_\alpha|p|^\alpha$ of Eq.~(\ref{eq__FSE}). We consider the class of two-term homogeneous relations $E^\gamma=A(mc^2)^\gamma+B(pc)^\gamma$ with positive constants $A$, $B$, and $\gamma$, which contains special relativity ($\gamma=2$, $A=B=1$). Requirement (R1) fixes $A=1$ and (R2) fixes $B=1$. Expanding for $p\ll mc$ gives $E\simeq mc^2+(mc^2/\gamma)(p/mc)^\gamma$, so that (R3) requires $\gamma=\alpha$. The three requirements therefore single out
\begin{equation}
E^\alpha=(mc^2)^\alpha+(pc)^\alpha ,
\label{eq__FR}
\end{equation}
which recovers special relativity for $\alpha=2$. The same relation was proposed earlier in Ref.~\cite{Wang2018} as the basis of a framework in which it is realized in a curved energy--momentum space. Our construction does not rely on that framework: it uses only Laskin's equation~\cite{Laskin2000b,Laskin2002} and the experimental requirement (R2). The uniqueness statement holds within the stated class; more general completions with additional scales are conceivable, but by Sec.~\ref{sec:naive} any such scale must leave the massless dispersion relation unchanged to an accuracy of order $10^{-12}$.

Equation~(\ref{eq__FR}) has the properties needed for a consistent description of neutrinos. Its non-relativistic limit is Laskin's equation: for $p\ll mc$,
\begin{equation}
E=mc^2\left[1+\left(\frac{p}{mc}\right)^\alpha\right]^{1/\alpha}\simeq mc^2+D_\alpha|p|^\alpha,
\label{eq__NR}
\end{equation}
with
\begin{equation}
D_\alpha=\frac{m^{1-\alpha}c^{2-\alpha}}{\alpha},
\label{eq__Dalpha}
\end{equation}
which has precisely the dimension (\ref{eq__Dunits}) and gives $D_2=1/2m$. In contrast with Eq.~(\ref{eq__naiveKG}), no additional scale is needed, because the mass itself sets $D_\alpha$. The wave equation whose plane-wave solutions obey Eq.~(\ref{eq__FR}), and which contains only spatial fractional derivatives, is
\begin{equation}
i\hbar\frac{\partial\psi}{\partial t}=\Big[(mc^2)^\alpha+c^\alpha(-\hbar^2\Delta)^{\alpha/2}\Big]^{1/\alpha}\psi ,
\label{eq__Salpeter}
\end{equation}
where the operator on the right is defined, like the Riesz derivative (\ref{eq__Riesz}), by its action in momentum space. It is self-adjoint, so the evolution is unitary. For $\alpha=2$ it reduces to the relativistic (spinless) Salpeter equation~\cite{Salpeter1952}. Expanding the operator for $p\ll mc$ and removing the rest energy reproduces Laskin's equation (\ref{eq__FSE}) with the coefficient (\ref{eq__Dalpha}). Equation~(\ref{eq__Salpeter}) thus makes explicit that the relativistic completion is a genuinely space-fractional theory, in which the L\'evy nonlocality enters through the quantum Riesz derivative. Massless states are luminal by construction. For massive states, differentiating Eq.~(\ref{eq__FR}) gives the group velocity $v_g=\rmd E/\rmd p=c\,(pc/E)^{\alpha-1}\le c$, so that for $E\gg mc^2$
\begin{equation}
1-\frac{v_g}{c}\simeq\frac{\alpha-1}{\alpha}\left(\frac{mc^2}{E}\right)^{\alpha}.
\label{eq__vFR}
\end{equation}
For $m\sim0.05$\,eV and $E\sim10$\,MeV this is $\sim10^{-17}$ for $\alpha\simeq2$ and $\sim10^{-13}$ even for $\alpha=1.5$, far below every time-of-flight bound~\cite{Longo1987,MINOS2015}. We note that Eq.~(\ref{eq__FR}) is not covariant under standard Lorentz transformations: for $\alpha\neq2$ the combination $E^\alpha-(pc)^\alpha$ is not a Lorentz invariant, so the relation cannot hold in all inertial frames. It belongs to the broad class of deformed dispersion relations studied in the context of curved momentum space and relative locality~\cite{AmelinoCamelia2011}, and we regard it as an effective description valid in the laboratory frame.

\section{Oscillation probabilities}
\label{sec:prob}

\subsection{Derivation of the oscillation phase}

Consider two flavors, $\nu_e$ and $\nu_\mu$, whose fields are related to the mass-eigenstate fields $\nu_1$ and $\nu_2$ by a unitary matrix,
\begin{equation}
\begin{pmatrix}\nu_e\\ \nu_\mu\end{pmatrix}=U\begin{pmatrix}\nu_1\\ \nu_2\end{pmatrix},
\label{eq__Udef}
\end{equation}
which for two flavors can be written as
\begin{equation}
U=\begin{pmatrix}\cos\theta&\sin\theta\\-\sin\theta&\cos\theta\end{pmatrix}
\begin{pmatrix}1&0\\0&e^{i\eta}\end{pmatrix},
\label{eq__U}
\end{equation}
where $\theta\in[0,\pi/2]$ is the mixing angle and $\eta$ is a Majorana-type phase; since physical observables depend on $\eta$ only through $e^{2i\eta}$, its physical range is $\eta\in[0,\pi)$. A general $2\times2$ unitary matrix depends on one angle and three phases. For Dirac neutrinos all three phases are unphysical, since they can be absorbed by rephasing the charged-lepton and neutrino fields. For Majorana neutrinos, the Majorana condition $\nu_j=\nu_j^{c}$ forbids rephasing the neutrino fields, and one phase, $\eta$, remains physical~\cite{GiuntiKim,Bilenky1980}.

The Majorana phase nevertheless drops out of all flavor-oscillation probabilities $\nu_\ell\to\nu_{\ell'}$, also in SFQM. To avoid confusion with the L\'evy index, we label flavors by $\ell,\ell'\in\{e,\mu\}$. With flavor states $\ket{\nu_\ell}=\sum_jU^*_{\ell j}\ket{\nu_j}$ and mass eigenstates acquiring phases $e^{-i\varphi_j}$ during propagation, the transition amplitude is
\begin{equation}
\mathcal{A}_{\ell\to\ell'}=\sum_{j}U^*_{\ell j}U_{\ell' j}\,e^{-i\varphi_j}.
\label{eq__amp}
\end{equation}
Since $U_{\ell 2}$ carries the factor $e^{i\eta}$ for every flavor $\ell$, the product $U^*_{\ell2}U_{\ell'2}$ is independent of $\eta$, and so is every amplitude. This argument uses only the structure of $U$; the fractional dynamics modifies the eigenphases $\varphi_j$ but not the mixing matrix, so the cancellation holds for every value of the L\'evy index. Lepton-number-violating neutrino--antineutrino transitions do depend on Majorana phases, but they are suppressed by the helicity factor $(m_jc^2/E)^2\sim10^{-21}$ at GeV energies and are unobservable in oscillation experiments~\cite{BilenkyPetcov1987}. Majorana phases remain observable only in lepton-number-violating processes, most notably neutrinoless double-$\beta$ decay, through the effective mass $m_{\beta\beta}=|\cos^2\theta\,m_1+\sin^2\theta\,e^{2i\eta}m_2|$ in the two-flavor case. In SFQM the dependence of $m_{\beta\beta}$ on $\eta$ is unchanged, but the masses $m_j$ inferred from oscillation data are modified (Sec.~\ref{sec:mass}), which shifts the predicted range of $m_{\beta\beta}$. In what follows we may therefore set $\eta=0$ without loss of generality, so that
\begin{equation}
\begin{aligned}
\ket{\nu_e}&=\cos\theta\ket{\nu_1}+\sin\theta\ket{\nu_2},\\
\ket{\nu_\mu}&=-\sin\theta\ket{\nu_1}+\cos\theta\ket{\nu_2}.
\end{aligned}
\label{eq__mix}
\end{equation}
We assume that both mass eigenstates obey Eq.~(\ref{eq__FR}) with the same, flavor-universal L\'evy index $\alpha$, that the neutrinos are ultrarelativistic, $E\gg m_jc^2$, and that they propagate in vacuum. Wave-packet effects are treated at the level of the group velocity, which suffices for the phase and the coherence length. The oscillation phase can be derived in two standard ways, which agree at leading order in $(m_jc^2/E)^\alpha$, the accuracy at which all results below hold.

At equal momentum $p$, Eq.~(\ref{eq__FR}) gives
\begin{equation}
E_j=pc\left[1+\left(\frac{m_jc^2}{pc}\right)^\alpha\right]^{1/\alpha}\simeq pc+\frac{(m_jc^2)^\alpha}{\alpha\,(pc)^{\alpha-1}} .
\label{eq__Ej}
\end{equation}
With $pc\simeq E$ and a travel time $t=L/v_g\simeq L/c$, whose corrections are of the order of Eq.~(\ref{eq__vFR}), the phase difference $\Phi_\alpha=(E_2-E_1)t/\hbar$ becomes
\begin{equation}
\Phi_\alpha=\frac{\Da\,L}{\alpha\hbar c\,E^{\alpha-1}},\qquad
\Da\equiv(m_2c^2)^\alpha-(m_1c^2)^\alpha .
\label{eq__phase}
\end{equation}
At equal energy $E$, instead, $p_jc=[E^\alpha-(m_jc^2)^\alpha]^{1/\alpha}\simeq E-(m_jc^2)^\alpha/(\alpha E^{\alpha-1})$, and $\Phi_\alpha=(p_1-p_2)L/\hbar$ again gives Eq.~(\ref{eq__phase}). The agreement of the two pictures is a non-trivial consistency check; for the naive completion of Sec.~\ref{sec:naive} it holds only when the travel time is computed with the anomalous group velocity (\ref{eq__vnaive}). We have also verified Eq.~(\ref{eq__phase}) numerically against the exact dispersion relation (\ref{eq__FR}) for $1.2\le\alpha\le2$ in both pictures.

The quantity $\Da$ is a fractional mass splitting with the dimension of energy$^\alpha$, in practice eV$^\alpha$. It plays the role that $\dm$ plays in standard QM, to which it reduces for $\alpha=2$. The phase (\ref{eq__phase}) is dimensionless, since $\Da L/(\hbar cE^{\alpha-1})$ has the dimension energy$^\alpha\times$length$/($energy$\times$length$\times$energy$^{\alpha-1})$. No new dimensionful constant appears: the only scales are the masses themselves.

\subsection{Oscillation probabilities}

Since the evolution is unitary and the mass eigenstates acquire pure phases $\varphi_j$, with $\varphi_2-\varphi_1=\Phi_\alpha$, the derivation proceeds as in standard QM. A muon neutrino produced at $L=0$ evolves into
\begin{equation}
\begin{aligned}
\ket{\nu_\mu(L)}={}&\cos\theta\sin\theta\left(e^{-i\varphi_2}-e^{-i\varphi_1}\right)\ket{\nu_e}\\
&+\left(\sin^2\theta\,e^{-i\varphi_1}+\cos^2\theta\,e^{-i\varphi_2}\right)\ket{\nu_\mu},
\end{aligned}
\label{eq__evolved}
\end{equation}
and projecting onto the flavor states we obtain
\begin{equation}
(P_{\mu e})_\alpha=(P_{e\mu})_\alpha=\sin^22\theta\,\sin^2\!\left(\frac{\Da L}{2\alpha\hbar c\,E^{\alpha-1}}\right),
\label{eq__Pme}
\end{equation}
and
\begin{equation}
(P_{\mu\mu})_\alpha=(P_{ee})_\alpha=1-(P_{\mu e})_\alpha ,
\label{eq__Pmm}
\end{equation}
so that $(P_{\mu e})_\alpha+(P_{\mu\mu})_\alpha=1$ exactly. For $\alpha=2$, Eq.~(\ref{eq__Pme}) reduces to the standard result $\sin^22\theta\,\sin^2(\dm L/4E\hbar c)$. The three-flavor generalization is immediate, with phases $\Delta_{\alpha,jk}L/(2\alpha\hbar cE^{\alpha-1})$, and the fractional splittings remain additive, $\Delta_{\alpha,31}=\Delta_{\alpha,32}+\Delta_{\alpha,21}$.

\subsection{Physical consequences}
\label{sec:consequences}

The phase depends on $L/E^{\alpha-1}$ rather than on $L/E$. The oscillation length and the energy of the $n$th extremum at fixed baseline are
\begin{equation}
L_{\rm osc}=\frac{2\pi\alpha\hbar c}{\Da}E^{\alpha-1},\qquad
E_n=\left[\frac{\Da L}{(2n-1)\pi\alpha\hbar c}\right]^{\frac{1}{\alpha-1}},
\label{eq__Losc}
\end{equation}
so that successive extrema are spaced as $(2n-1)^{-1/(\alpha-1)}$ instead of $(2n-1)^{-1}$, whereas the oscillation remains periodic in $L$. In the classification of Ref.~\cite{Fogli1999}, which writes the phase as proportional to $L\,E^n$, SFQM corresponds to
\begin{equation}
n=1-\alpha ,
\label{eq__n}
\end{equation}
which interpolates between standard oscillations ($n=-1$, $\alpha=2$) and energy-independent oscillations ($n=0$, $\alpha\to1$). At a single energy, a change of $\alpha$ can be compensated by a change of $\Da$, and an experiment that analyzes its data with the standard formula extracts the effective splitting
\begin{equation}
\dm_{\rm eff}(E)=\frac{2}{\alpha}\,\Da\,E^{2-\alpha}\ \propto\ E^{2-\alpha}.
\label{eq__dmeff}
\end{equation}
Measurements at different energies, or the spectral shape within one experiment, break this degeneracy. The total probability is exactly one and the maximal transition probability is $\sin^22\theta$, so that SFQM leaves unitarity and the oscillation amplitude untouched and modifies only the phase.

Oscillations measure $\Da=(m_2c^2)^\alpha-(m_1c^2)^\alpha$ rather than $\dm$. For fixed masses and $m_1=0$, the deviation of the phase from its standard value $\Phi_2$ is enhanced, to first order in $2-\alpha$, by the large logarithm $\ln(E/m_2c^2)\approx24$--$25$ at GeV energies,
\begin{equation}
\frac{\Phi_\alpha}{\Phi_2}=\frac{2}{\alpha}\left(\frac{E}{m_2c^2}\right)^{2-\alpha}\simeq1+(2-\alpha)\left(\frac12+\ln\frac{E}{m_2c^2}\right).
\label{eq__enh}
\end{equation}
Because the masses are not known independently, this enhancement is not directly observable in oscillations, but it changes the absolute masses inferred from oscillation data, as discussed in Sec.~\ref{sec:mass}. In matter, the forward-scattering potential $V_{\rm CC}$ enters through minimal coupling, $E\to E-V_{\rm CC}$ in Eq.~(\ref{eq__FR}), which gives $E\simeq V_{\rm CC}+pc+(m_jc^2)^\alpha/[\alpha(pc)^{\alpha-1}]$. The effective flavor Hamiltonian is therefore $U\,\mathrm{diag}[(m_jc^2)^\alpha]\,U^\dagger/(\alpha E^{\alpha-1})+\mathrm{diag}(V_{\rm CC},0)$, and the Mikheyev--Smirnov--Wolfenstein resonance occurs at $E^{\alpha-1}=\Da\cos2\theta/(\alpha V_{\rm CC})$, i.e., at an energy shifted with respect to the standard one.

The two mass eigenstates also propagate with slightly different group velocities. From $v_g=c\,(pc/E)^{\alpha-1}$ at fixed $E$, we find
\begin{equation}
\frac{\Delta v_g}{c}=\frac{\alpha-1}{\alpha}\,\frac{\Da}{E^\alpha},
\label{eq__dv}
\end{equation}
which reduces to the standard $\dm c^4/2E^2$ for $\alpha=2$ and which we have checked against the exact dispersion relation. Wave packets of spatial width $\sigma_x$ separate, and the oscillations are damped, after the coherence length $L_{\rm coh}\sim\sigma_xc/\Delta v_g=\alpha\sigma_xE^\alpha/[(\alpha-1)\Da]$. The number of oscillation lengths before decoherence is then
\begin{equation}
\frac{L_{\rm coh}}{L_{\rm osc}}\sim\frac{1}{2\pi(\alpha-1)}\,\frac{\sigma_xE}{\hbar c},
\label{eq__coh}
\end{equation}
independent of $\Da$. For $\alpha=2$ this is the familiar ratio of the wave-packet width to the de Broglie wavelength. For $\alpha<2$ it is enhanced by $1/(\alpha-1)$, because the group velocities of the mass eigenstates converge as $\alpha\to1$. For terrestrial experiments both lengths are irrelevant compared with the baselines, but Eq.~(\ref{eq__coh}) matters for astrophysical neutrinos.

\subsection{Relation to generic tests of the energy dependence}
\label{sec:generic}

Phenomenological analyses have long parametrized the oscillation phase as $\propto L\,E^n$, with $n=-1$ for mass-induced oscillations, $n=0$ for energy-independent mechanisms, and $n\ge0$ for various Lorentz-violating terms~\cite{Fogli1999,KosteleckyMewes2004}. One may therefore ask whether SFQM is merely the special case $n=1-\alpha$. It is not, for four reasons, each of which is a testable prediction. (i) The L\'evy range $1<\alpha\le2$ maps onto $-1\le n<0$, so SFQM can only make the phase decrease with energy more slowly than in standard QM; deviations in the opposite direction would falsify it. (ii) A single index governs all mass splittings, so the solar and atmospheric phases share the same exponent and the effective splittings must satisfy $\dm_{\rm eff,21}(E)/\dm_{\rm eff,31}(E)=\Delta_{\alpha,21}/\Delta_{\alpha,31}$ at every energy, a constraint that a generic parametrization fitted sector by sector does not impose. (iii) In a generic $LE^n$ model the coefficient of the phase is a free parameter, whereas in SFQM it is fixed by the masses through $\Da$, which links oscillation data, absolute-mass measurements, and cosmology. (iv) The same dispersion relation that produces the phase also fixes the group velocities [Eqs.~(\ref{eq__vFR}) and (\ref{eq__dv})] and the non-relativistic limit [Eq.~(\ref{eq__NR})], so that the framework is connected to Laskin's L\'evy path-integral formulation through its non-relativistic limit rather than being an ad hoc modification of the phase.

\section{Numerical results}
\label{sec:results}

\begin{figure*}[t]
\centering
\includegraphics[width=\textwidth]{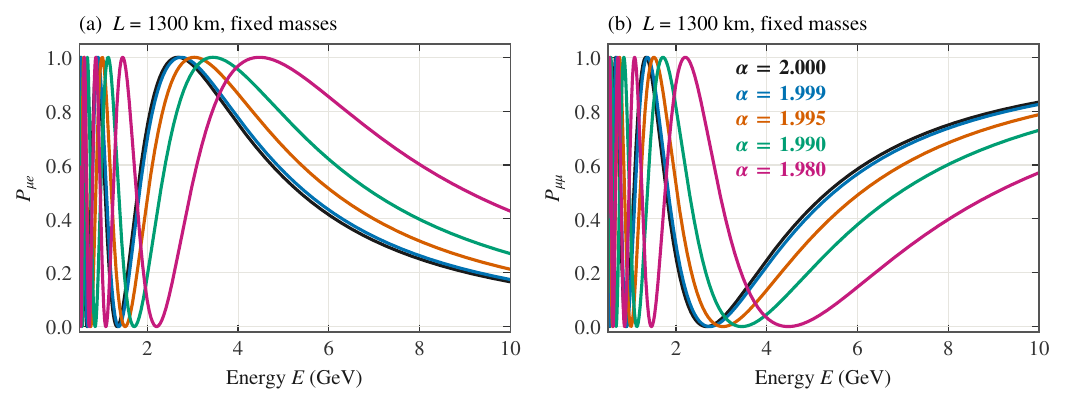}
\caption{(a) Appearance probability $(P_{\mu e})_\alpha$ and (b) survival probability $(P_{\mu\mu})_\alpha$ versus energy at $L=1300$\,km for fixed masses (benchmark A: $m_1=0$, $m_2=0.0505$\,eV, $\theta=45^\circ$). The black curve is standard QM ($\alpha=2$).}
\label{fig__fixed_mass}
\end{figure*}

We take $\theta=45^\circ$ and $\dm=2.55\times10^{-3}$\,eV$^2$ and consider two benchmarks. In benchmark A the masses are fixed, $m_1=0$ and $m_2=\sqrt{\dm}=0.0505$\,eV, and $\alpha$ is varied; this shows how strongly the phase depends on $\alpha$ for given masses. In benchmark B the splitting $\Da=\frac{\alpha}{2}\dm E_{\rm ref}^{\,\alpha-2}$ is chosen such that the phase coincides with the standard one at $E_{\rm ref}=2.674$\,GeV, the first oscillation maximum at the baseline $L=1300$\,km of the Deep Underground Neutrino Experiment (DUNE)~\cite{DUNE2020}. This removes the degeneracy (\ref{eq__dmeff}) at $E_{\rm ref}$ and isolates the spectral distortion. Smaller values of $\alpha$, which are constrained by the data of Sec.~\ref{sec:bounds}, are included to display the structure of the effect across the L\'evy range.

\begin{figure*}[t]
\centering
\includegraphics[width=\textwidth]{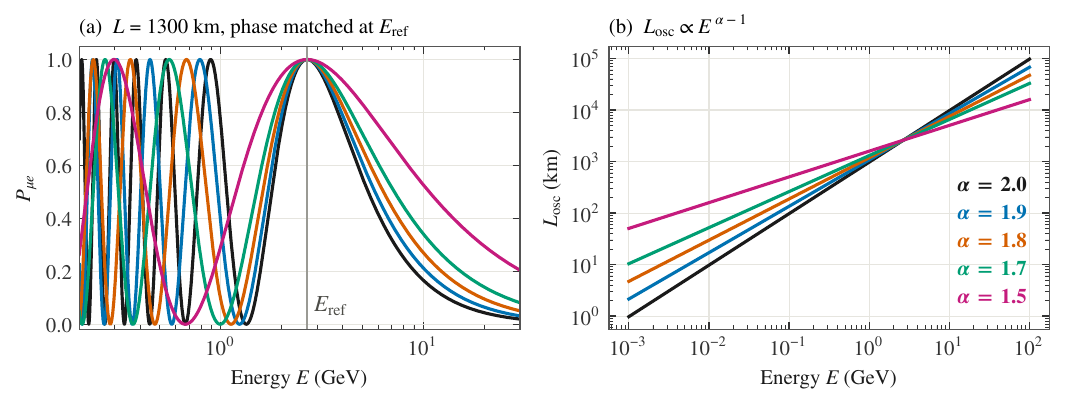}
\caption{(a) Appearance probability at $L=1300$\,km for benchmark B, in which the phase is matched to the standard one at $E_{\rm ref}=2.674$\,GeV (vertical gray line), for values of $\alpha$ across the L\'evy range. (b) Oscillation length versus energy, $L_{\rm osc}\propto E^{\alpha-1}$; all curves cross at $E_{\rm ref}$.}
\label{fig__spectral_distortion}
\end{figure*}

Figure~\ref{fig__fixed_mass} shows benchmark A at the DUNE baseline. Even values of $\alpha$ very close to two produce large effects: the first maximum of $(P_{\mu e})_\alpha$ moves from $2.67$\,GeV for $\alpha=2$ to $2.74$, $3.04$, $3.45$, and $4.47$\,GeV for $\alpha=1.999$, $1.995$, $1.99$, and $1.98$, respectively. This sensitivity is a direct consequence of the logarithmic enhancement (\ref{eq__enh}). The survival minimum moves accordingly, and $(P_{\mu e})_\alpha+(P_{\mu\mu})_\alpha=1$ holds at all energies.

\begin{figure*}[t]
\centering
\includegraphics[width=0.95\textwidth]{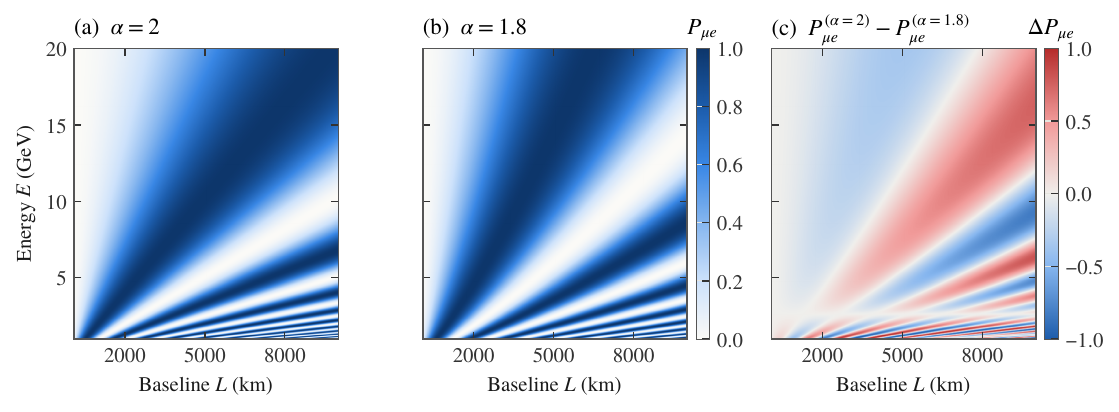}
\caption{Oscillograms of $P_{\mu e}$ in the $(L,E)$ plane for benchmark B: (a) $\alpha=2$, (b) $\alpha=1.8$, and (c) their difference. Standard fringes are straight lines, $L\propto E$, whereas space-fractional fringes follow $L\propto E^{\alpha-1}$.}
\label{fig__oscillograms}
\end{figure*}

Figure~\ref{fig__spectral_distortion}(a) shows benchmark B over the full L\'evy range. By construction the first maximum stays at $E_{\rm ref}$, but the higher-order extrema are displaced toward lower energies: according to Eq.~(\ref{eq__Losc}), the second maximum lies at $0.89$, $0.79$, $0.68$, $0.56$, and $0.30$\,GeV for $\alpha=2$, $1.9$, $1.8$, $1.7$, and $1.5$, while above $E_{\rm ref}$ the probability decreases more slowly than in the standard case. This distortion of the spectral shape at a single baseline is the cleanest signature of SFQM: it cannot be absorbed into $\Da$ and is accessible to any experiment that resolves several oscillation extrema. Figure~\ref{fig__spectral_distortion}(b) shows the corresponding oscillation length, whose slope on a logarithmic plot is $\alpha-1$ instead of $1$.

Figure~\ref{fig__oscillograms} compares the oscillation pattern in the $(L,E)$ plane. Standard fringes are straight lines through the origin, $L/E=\text{const}$, whereas the space-fractional fringes follow the curves $L/E^{\alpha-1}=\text{const}$ and bend away from the standard ones at low energies. Along any line of constant energy the pattern remains periodic in $L$, so that the entire effect is carried by the energy axis. The difference map in panel (c) reaches order unity in the multi-fringe region, showing that small departures of $\alpha$ from two accumulate large phase differences over many oscillation cycles.

\section{Confronting the model with data}
\label{sec:bounds}

\subsection{Multi-energy scaling test}

Equation~(\ref{eq__dmeff}) predicts that the atmospheric splitting extracted under the standard hypothesis grows with energy as $E^{2-\alpha}$. We use the published values of $\dm_{32}$ for normal ordering listed in Table~\ref{tab__data}. Each value is assigned the energy of the first oscillation extremum at its baseline, $E_{\rm osc}=\dm L/(2\pi\hbar c)$, which dominates each measurement.

\begin{table}[b]
\caption{Determinations of $\dm_{32}$ (normal ordering, in units of $10^{-3}$\,eV$^2$) used in the multi-energy scaling test, with the baseline $L$ and the energy $E_{\rm osc}$ of the first oscillation extremum. For IceCube DeepCore, $L$ is the Earth diameter, characteristic of the upgoing events that drive the first $\nu_\mu$ disappearance minimum.}
\label{tab__data}
\begin{ruledtabular}
\begin{tabular}{lccc}
Experiment & $L$ (km) & $E_{\rm osc}$ (GeV) & $\dm_{32}$\\
\hline
Daya Bay~\cite{DayaBay2023} & 1.65 & 0.0033 & $2.466\pm0.060$\\
T2K~\cite{T2K2025} & 295 & 0.59 & $2.506^{+0.039}_{-0.052}$\\
NOvA~\cite{NOvA2025} & 810 & 1.63 & $2.431^{+0.036}_{-0.034}$\\
IceCube~\cite{IceCube2025} & 12\,700 & 25.6 & $2.40^{+0.05}_{-0.04}$\\
\end{tabular}
\end{ruledtabular}
\end{table}

A weighted least-squares fit of $\ln\dm_{32}=a+(2-\alpha)\ln E_{\rm osc}$, with symmetrized Gaussian uncertainties, gives
\begin{equation}
2-\alpha=-0.0035\pm0.0034,
\label{eq__fit}
\end{equation}
consistent with $\alpha=2$. Since the best fit lies slightly outside the physical region $\alpha\le2$, we quote a Bayesian limit with a flat prior on $\alpha\le2$, which in this situation is more conservative than the naive frequentist limit:
\begin{equation}
\alpha>1.995\ (95\%),\qquad\alpha>1.996\ (90\%).
\label{eq__bound}
\end{equation}
The expected sensitivity for a true value $\alpha=2$ is $\alpha>1.993$ at $95\%$, so the data perform as anticipated. Figure~\ref{fig__data_scaling} shows the data together with the scaling (\ref{eq__dmeff}).

The strength of this test lies in its lever arm: the four measurements span almost four decades in energy, so that even a per-mille departure of $\alpha$ from two would produce a visible trend across Fig.~\ref{fig__data_scaling}, whereas the data are flat within their uncertainties ($\chi^2_{\rm min}=2.0$ for two degrees of freedom). Each collaboration extracted $\dm_{32}$ from a full three-flavor analysis that includes matter effects; our test uses these published values directly and probes their energy dependence. Assigning to each determination the energy of its first oscillation extremum is an effective description of experiments with broad spectra, so the test constrains the energy scaling of the published splittings; a three-flavor fit to the spectral likelihoods of the individual experiments, for which the formalism of Sec.~\ref{sec:prob} is directly suited, will sharpen it further. Daya Bay measures the reactor splitting $\Delta m^2_{ee}=(2.519\pm0.060)\times10^{-3}$\,eV$^2$ at a flux-averaged far-hall baseline of about $1.65$\,km, and the value of $\dm_{32}$ in Table~\ref{tab__data} is the collaboration's three-flavor conversion for normal ordering~\cite{DayaBay2023}; NOvA has emphasized that the agreement of accelerator and reactor determinations is itself a probe of the mass ordering~\cite{NOvA2025}, and the same comparison, extended across energies, is what makes the present test sensitive to $\alpha$. The result is robust: replacing the NOvA Bayesian value by its frequentist result, $\dm_{32}=2.441^{+0.035}_{-0.031}\times10^{-3}$\,eV$^2$~\cite{NOvA2025}, gives $2-\alpha=-0.0034\pm0.0034$ and again $\alpha>1.995$ at $95\%$. The bound is consistent with, and about two orders of magnitude tighter than, the range $1.5\lesssim\alpha\le2$ implied by Eq.~(\ref{eq__n}) for the early Super-Kamiokande analysis with a free energy exponent, $n=-0.9\pm0.4$ at $90\%$ C.L.~\cite{Fogli1999}. Its reach will grow rapidly with spectral data that resolve several oscillation extrema at a fixed baseline, from JUNO, IceCube, and the long-baseline program. For two determinations of the same splitting at energies $E_1$ and $E_2$ with fractional uncertainties $\sigma_1$ and $\sigma_2$, Eq.~(\ref{eq__dmeff}) gives the sensitivity $\sigma(2-\alpha)\simeq\sqrt{\sigma_1^2+\sigma_2^2}/\ln(E_2/E_1)$. A reactor measurement of $\dm_{31}$ at $4$\,MeV and an accelerator measurement at $2.5$\,GeV, each with the sub-percent precision of $0.5\%$ expected in the coming decade, would reach $\sigma(2-\alpha)\approx1.1\times10^{-3}$, a threefold improvement.

\subsection{Absolute neutrino masses}
\label{sec:mass}

\begin{figure*}[t]
\centering
\begin{minipage}[t]{0.48\textwidth}
\centering
\includegraphics[width=\linewidth]{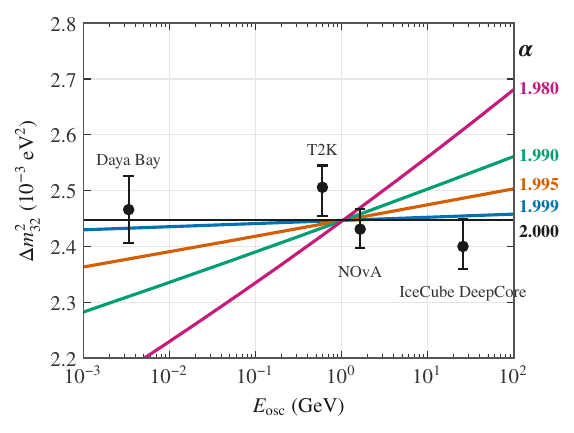}
\caption{Measured $\dm_{32}$ versus the energy of the first oscillation extremum of each experiment (Table~\ref{tab__data}), together with the space-fractional scaling $\dm_{\rm eff}\propto E^{2-\alpha}$ of Eq.~(\ref{eq__dmeff}) for several values of $\alpha$ (labeled at the right), each normalized to the data. The horizontal black line is standard QM ($\alpha=2$).}
\label{fig__data_scaling}
\end{minipage}\hfill
\begin{minipage}[t]{0.48\textwidth}
\centering
\includegraphics[width=\linewidth]{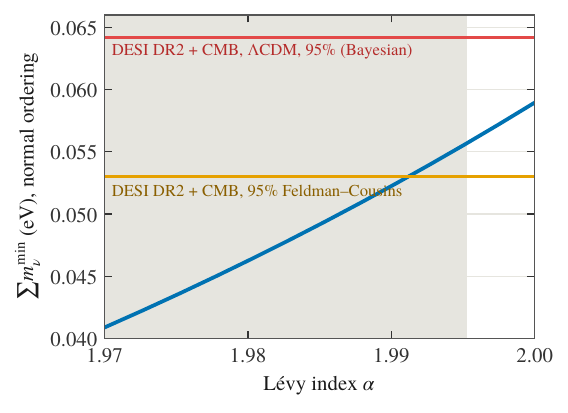}
\caption{Minimal sum of neutrino masses (normal ordering) inferred from oscillation data in SFQM as a function of the L\'evy index. The red and gold lines are the DESI DR2+CMB $95\%$ upper limits in $\Lambda$CDM from the Bayesian ($0.0642$\,eV) and Feldman--Cousins ($0.053$\,eV) analyses~\cite{DESI2025}; the gray band, $\alpha<1.995$, is disfavored by the multi-energy test of Eq.~(\ref{eq__bound}).}
\label{fig__mass_sum}
\end{minipage}
\end{figure*}

Because oscillations measure $\Da$, the absolute masses inferred from them depend on $\alpha$. In normal ordering with $m_1=0$, one has $m_jc^2=\Delta_{\alpha,j1}^{1/\alpha}$, with $\Delta_{\alpha,j1}=\frac{\alpha}{2}\dm_{j1}E^{\alpha-2}$ following from Eq.~(\ref{eq__dmeff}) for a splitting measured at energy $E$. Using $\dm_{21}=7.5\times10^{-5}$\,eV$^2$ at reactor energies ($E\simeq4$\,MeV) and $\dm_{31}=2.53\times10^{-3}$\,eV$^2$ at accelerator energies ($E\simeq1.6$\,GeV), the minimal sum $\sum m_\nu=m_2+m_3$ decreases from $0.059$\,eV at $\alpha=2$ to $0.058$, $0.055$, and $0.052$\,eV at $\alpha=1.999$, $1.995$, and $1.99$, as shown in Fig.~\ref{fig__mass_sum}.

This result has direct implications for cosmology. In $\Lambda$CDM, baryon acoustic oscillation data from DESI DR2 combined with CMB data give $\sum m_\nu<0.0642$\,eV at $95\%$, close to the oscillation lower limit of $0.059$\,eV, and analyses that account for the physical boundary report a tension with that limit~\cite{DESI2025}. Within the range allowed by Eq.~(\ref{eq__bound}), SFQM lowers the oscillation limit by up to about $6\%$, to $0.055$\,eV at $\alpha=1.995$. SFQM therefore moves the oscillation floor toward the cosmological limits and makes a sharp prediction: for every $\alpha$ allowed by oscillation data, $\sum m_\nu\ge0.055$\,eV in normal ordering. The Feldman--Cousins limit of $0.053$\,eV would be reached at $\alpha\simeq1.991$ (Fig.~\ref{fig__mass_sum}), so that forthcoming cosmological surveys, together with improved spectral oscillation data, can test the model from two independent directions. More generally, the result demonstrates that the inference from oscillation splittings to absolute masses depends on the kinetic dynamics, an aspect that is usually taken for granted. The masses probed by cosmology are, to leading order, unaffected, since at rest Eq.~(\ref{eq__FR}) gives $E=mc^2$ and the late-time neutrino energy density is dominated by the rest energy. Strictly, the cosmological limit was derived with the standard dispersion relation. Integrating Eq.~(\ref{eq__FR}) over the relic Fermi--Dirac distribution for $\alpha=1.995$ and $m_\nu=0.021$\,eV changes the neutrino energy density by less than $0.1\%$ at all redshifts, whereas the mean thermal speed is larger by about $2\%$ today and $0.6\%$ at $z=10$, which would shift the free-streaming scale by a similar amount. The cosmological bound is therefore insensitive to the fractional dynamics at the percent level, and it can be confronted directly with the SFQM prediction for the minimal mass sum; a dedicated Boltzmann treatment would refine this statement further.

\section{Discussion}
\label{sec:disc}

The central lesson of this work is that the consequences of L\'evy-type nonlocality for neutrinos are fixed by symmetry and phenomenology rather than by choice. Laskin's equation determines only the non-relativistic kinetic term; it is the combination of the correct rest energy, luminal propagation of massless states, and the non-relativistic limit that selects the dispersion relation (\ref{eq__FR}) within the class of two-term homogeneous relations, and with it a theory that introduces no new parameter beyond $\alpha$ itself. The coefficient $D_\alpha$, which in SFQM is usually treated as an independent constant, is then determined by the particle mass, Eq.~(\ref{eq__Dalpha}). Neutrino oscillations thus provide a setting in which fractional quantum mechanics becomes fully predictive: the phase, the probabilities, the group velocities, the coherence length, and the matter resonance all follow from a single index. At the same time, the analysis of Sec.~\ref{sec:naive} shows how powerful the requirement of luminal propagation is. The SN1987A data exclude the most direct relativistic extension of SFQM at the level of $10^{-12}$, so that any viable fractional dynamics of relativistic particles must take the form identified here.

The framework connects several observables that are usually treated separately. The energy exponent of the oscillation phase, the ratio of solar and atmospheric splittings at different energies, the absolute masses inferred from oscillations, and the sum of neutrino masses probed by cosmology are all controlled by the same L\'evy index. This makes the model falsifiable in several independent ways: a phase that falls with energy faster than $1/E$, a different energy exponent in the solar and atmospheric sectors, or a cosmological sum below the oscillation floor of Fig.~\ref{fig__mass_sum} would each rule it out. The dispersion relation (\ref{eq__FR}) is defined in the laboratory frame and belongs to the family of deformed dispersion relations studied in the context of curved momentum space and relative locality~\cite{AmelinoCamelia2011}; embedding it in a deformed relativistic symmetry and in a fractional quantum field theory~\cite{Herrmann2008,Calcagni2021} is a natural direction that would connect L\'evy nonlocality in quantum mechanics with nonlocal approaches to spacetime. A flavor-universal L\'evy index is the natural choice, since flavor-dependent indices would generate Lorentz-violating effects of the type that are already tightly constrained~\cite{KosteleckyMewes2004}.

The framework also opens a broader program. The natural next step is the three-flavor generalization with matter effects, which follows directly from the effective Hamiltonian of Sec.~\ref{sec:consequences} and in which the interplay of the L\'evy index with leptonic $CP$ violation~\cite{GiuntiKim,PDG2024} can be examined. Equally natural directions are the geometric and topological phases of neutrino oscillations~\cite{Mehta2009}, whose structure on the flavor sphere is sensitive to the $L/E^{\alpha-1}$ dependence of the dynamical phase; temporal quantum correlations such as the Leggett--Garg inequality, already shown to be violated in neutrino oscillations~\cite{Formaggio2016}; collective flavor oscillations in neutrino-dense environments~\cite{Duan2010}; and decoherence in turbulent astrophysical media~\cite{Bao2026}. The three-flavor analysis will also allow a spectral likelihood analysis of JUNO, Daya Bay, IceCube, and DUNE data, in which the distinctive displacement of the higher-order extrema in Fig.~\ref{fig__spectral_distortion} can be resolved within a single experiment. The $1/(\alpha-1)$ enhancement of the coherence length, Eq.~(\ref{eq__coh}), makes supernova and high-energy astrophysical neutrinos a promising complementary probe, and the modified MSW resonance energy can be tested with solar and supernova neutrinos. Finally, since the fractional Schr\"odinger equation has already been emulated optically~\cite{Longhi2015,Zhang2015,Liu2023}, the flavor oscillations derived here, with their $L/E^{\alpha-1}$ scaling, could be realized in two-mode photonic analogues, offering a laboratory demonstration of space-fractional interference.

\section{Conclusions}
\label{sec:conc}

We have formulated two-flavor neutrino oscillations in space-fractional quantum mechanics. Since neutrinos are ultrarelativistic, Laskin's non-relativistic fractional Schr\"odinger equation must be completed relativistically, and the completion matters. A universal Riesz kinetic term with a fixed momentum scale makes neutrino speeds energy dependent and is excluded by SN1987A at $2-\alpha\lesssim3\times10^{-12}$. Requiring the correct rest energy, luminal massless states, and Laskin's equation as the non-relativistic limit singles out the dispersion relation $E^\alpha=(mc^2)^\alpha+(pc)^\alpha$ within the class of two-term homogeneous relations. It gives $D_\alpha=m^{1-\alpha}c^{2-\alpha}/\alpha$ and yields the oscillation phase $\Phi_\alpha=\Da L/(\alpha\hbar cE^{\alpha-1})$. The resulting oscillations are unitary and depend on $L/E^{\alpha-1}$, and the ratio of coherence to oscillation length is enhanced by $1/(\alpha-1)$. They are governed by a fractional mass splitting of dimension energy$^\alpha$, so that no new dimensionful constant is required, and Majorana phases cancel in all flavor-oscillation probabilities, as in standard QM. The model goes beyond a generic energy-exponent parametrization: it restricts the exponent to $[-1,0)$, imposes it on all splittings, and ties the oscillation frequencies to the absolute masses. A multi-energy scaling test on published data gives $\alpha>1.995$, and within this range the minimal neutrino-mass sum inferred from oscillations is lowered by up to $6\%$, leading to the prediction $\sum m_\nu\ge0.055$\,eV in normal ordering. Spectral measurements that resolve several oscillation extrema at a fixed baseline, such as those of JUNO, IceCube, and DUNE, offer the most direct test of space-fractional dynamics in the neutrino sector, while the three-flavor case with $CP$ violation, the geometric and topological phases of neutrino oscillations, and collective oscillations in dense media are natural directions for extending the present framework.

\begin{acknowledgments}
MU is sincerely grateful to Prof. P. Senthilkumaran, Optics and Photonics Centre, IIT Delhi, for his unwavering support and encouragement of the research activities. PVM acknowledges the FCT grant UID/212/2025 CMA-UBI, as well as the COST Actions CA23130 (Bridging High and Low Energies in Search of Quantum Gravity, BridgeQG) and CA23115 (Relativistic Quantum Information, RQI).
\end{acknowledgments}

\bibliography{neutrino_sfqm}

@book{GiuntiKim,
  author        = {C. Giunti and C. W. Kim},
  title         = {{Fundamentals of Neutrino Physics and Astrophysics}},
  publisher     = {Oxford University Press},
  address       = {Oxford},
  year          = {2007},
}

@article{PDG2024,
  author        = {S. Navas and others},
  collaboration = {Particle Data Group},
  title         = {{Review of particle physics}},
  journal       = {Phys. Rev. D},
  volume        = {110},
  pages         = {030001},
  year          = {2024},
}

@article{KosteleckyMewes2004,
  author        = {V. A. Kosteleck\'y and M. Mewes},
  title         = {{Lorentz and CPT violation in neutrinos}},
  journal       = {Phys. Rev. D},
  volume        = {69},
  pages         = {016005},
  year          = {2004},
}

@article{Fogli1999,
  author        = {G. L. Fogli and E. Lisi and A. Marrone and G. Scioscia},
  title         = {{Testing violations of special and general relativity through the energy dependence of $\nu_\mu\leftrightarrow\nu_\tau$ oscillations in the Super-Kamiokande atmospheric neutrino experiment}},
  journal       = {Phys. Rev. D},
  volume        = {60},
  pages         = {053006},
  year          = {1999},
}

@article{Ohlsson2016,
  author        = {T. Ohlsson},
  title         = {{Non-Hermitian neutrino oscillations in matter with $\mathcal{PT}$ symmetric Hamiltonians}},
  journal       = {Europhys. Lett.},
  volume        = {113},
  pages         = {61001},
  year          = {2016},
}

@article{Ohlsson2021,
  author        = {T. Ohlsson and S. Zhou},
  title         = {{Transition probabilities for flavor eigenstates of non-Hermitian Hamiltonians in the $\mathcal{PT}$-broken phase}},
  journal       = {J. Math. Phys.},
  volume        = {62},
  pages         = {042104},
  year          = {2021},
}

@article{Bender1998,
  author        = {C. M. Bender and S. Boettcher},
  title         = {{Real spectra in non-Hermitian Hamiltonians having $\mathcal{PT}$ symmetry}},
  journal       = {Phys. Rev. Lett.},
  volume        = {80},
  pages         = {5243},
  year          = {1998},
}

@article{Bender1999,
  author        = {C. M. Bender and S. Boettcher and P. N. Meisinger},
  title         = {{$\mathcal{PT}$-symmetric quantum mechanics}},
  journal       = {J. Math. Phys.},
  volume        = {40},
  pages         = {2201},
  year          = {1999},
}

@book{Feynman,
  author        = {R. P. Feynman and A. R. Hibbs},
  title         = {{Quantum Mechanics and Path Integrals}},
  publisher     = {McGraw-Hill},
  address       = {New York},
  year          = {1965},
}

@article{Laskin2000a,
  author        = {N. Laskin},
  title         = {{Fractional quantum mechanics and L\'evy path integrals}},
  journal       = {Phys. Lett. A},
  volume        = {268},
  pages         = {298},
  year          = {2000},
}

@article{Laskin2000b,
  author        = {N. Laskin},
  title         = {{Fractional quantum mechanics}},
  journal       = {Phys. Rev. E},
  volume        = {62},
  pages         = {3135},
  year          = {2000},
}

@article{Laskin2002,
  author        = {N. Laskin},
  title         = {{Fractional Schr\"odinger equation}},
  journal       = {Phys. Rev. E},
  volume        = {66},
  pages         = {056108},
  year          = {2002},
}

@book{Podlubny,
  author        = {I. Podlubny},
  title         = {{Fractional Differential Equations}},
  publisher     = {Academic Press},
  address       = {San Diego},
  year          = {1999},
}

@book{Kilbas,
  author        = {A. A. Kilbas and H. M. Srivastava and J. J. Trujillo},
  title         = {{Theory and Applications of Fractional Differential Equations}},
  publisher     = {Elsevier},
  address       = {Amsterdam},
  year          = {2006},
}

@article{Bayin2016,
  author        = {S. {\c{S}}. Bay{\i}n},
  title         = {{Definition of the Riesz derivative and its application to space fractional quantum mechanics}},
  journal       = {J. Math. Phys.},
  volume        = {57},
  pages         = {123501},
  year          = {2016},
}

@article{Naber2004,
  author        = {M. Naber},
  title         = {{Time fractional Schr\"odinger equation}},
  journal       = {J. Math. Phys.},
  volume        = {45},
  pages         = {3339},
  year          = {2004},
}

@article{Achar2013,
  author        = {B. N. N. Achar and B. T. Yale and J. W. Hanneken},
  title         = {{Time fractional Schr\"odinger equation revisited}},
  journal       = {Adv. Math. Phys.},
  volume        = {2013},
  pages         = {290216},
  year          = {2013},
}

@article{Laskin2017,
  author        = {N. Laskin},
  title         = {{Time fractional quantum mechanics}},
  journal       = {Chaos Solitons Fractals},
  volume        = {102},
  pages         = {16},
  year          = {2017},
}

@article{WangXu2007,
  author        = {S. Wang and M. Xu},
  title         = {{Generalized fractional Schr\"odinger equation with space-time fractional derivatives}},
  journal       = {J. Math. Phys.},
  volume        = {48},
  pages         = {043502},
  year          = {2007},
}

@article{DongXu2007,
  author        = {J. Dong and M. Xu},
  title         = {{Some solutions to the space fractional Schr\"odinger equation using momentum representation method}},
  journal       = {J. Math. Phys.},
  volume        = {48},
  pages         = {072105},
  year          = {2007},
}

@article{Hasan2018a,
  author        = {M. Hasan and B. P. Mandal},
  title         = {{New scattering features in non-Hermitian space fractional quantum mechanics}},
  journal       = {Ann. Phys. (NY)},
  volume        = {396},
  pages         = {371},
  year          = {2018},
}

@article{Hasan2018b,
  author        = {M. Hasan and B. P. Mandal},
  title         = {{Tunneling time in space fractional quantum mechanics}},
  journal       = {Phys. Lett. A},
  volume        = {382},
  pages         = {248},
  year          = {2018},
}

@article{Kirichenko2018,
  author        = {E. Kirichenko and V. Stephanovich},
  title         = {{Confinement of L\'evy flights in a parabolic potential and fractional quantum oscillator}},
  journal       = {Phys. Rev. E},
  volume        = {98},
  pages         = {052127},
  year          = {2018},
}

@article{ElNabulsi2019,
  author        = {R. A. El-Nabulsi},
  title         = {{Some implications of position-dependent mass quantum fractional Hamiltonian in quantum mechanics}},
  journal       = {Eur. Phys. J. Plus},
  volume        = {134},
  pages         = {192},
  year          = {2019},
}

@article{Medina2019,
    author        = {L. Y. Medina and F. {N\'u\~nez-Zarur} and J. F. P\'erez-Torres},
  title         = {{Nonadiabatic effects in the nuclear probability and flux densities through the fractional Schr\"odinger equation}},
  journal       = {Int. J. Quantum Chem.},
  volume        = {119},
  pages         = {e25952},
  year          = {2019},
}

@article{Hasan2020,
  author        = {M. Hasan and B. P. Mandal},
  title         = {{Tunneling time from locally periodic potential in space fractional quantum mechanics}},
  journal       = {Eur. Phys. J. Plus},
  volume        = {135},
  pages         = {127},
  year          = {2020},
}

@article{Singh2023,
  author        = {V. N. Singh and M. Umar and M. Hasan and B. P. Mandal},
  title         = {{Quantum tunneling from family of Cantor potentials in fractional quantum mechanics}},
  journal       = {Ann. Phys. (NY)},
  volume        = {450},
  pages         = {169236},
  year          = {2023},
}

@article{Umar2025,
  author        = {M. Umar and V. N. Singh and B. P. Mandal},
  title         = {{Tunneling time in non-Hermitian space fractional quantum mechanics}},
  journal       = {J. Math. Phys.},
  volume        = {67},
  pages         = {072103},
  year          = {2026},
}

@article{Zhang2015,
  author        = {Y. Zhang and X. Liu and M. R. Beli\'c and W. Zhong and Y. Zhang and M. Xiao},
  title         = {{Propagation dynamics of a light beam in a fractional Schr\"odinger equation}},
  journal       = {Phys. Rev. Lett.},
  volume        = {115},
  pages         = {180403},
  year          = {2015},
}

@article{Longhi2015,
  author        = {S. Longhi},
  title         = {{Fractional Schr\"odinger equation in optics}},
  journal       = {Opt. Lett.},
  volume        = {40},
  pages         = {1117},
  year          = {2015},
}

@article{Zhang2016,
  author        = {Y. Zhang and H. Zhong and M. R. Beli\'c and N. Ahmed and Y. Zhang and M. Xiao},
  title         = {{Diffraction-free beams in fractional Schr\"odinger equation}},
  journal       = {Sci. Rep.},
  volume        = {6},
  pages         = {23645},
  year          = {2016},
}

@article{Zhang2017,
  author        = {Y. Zhang and R. Wang and H. Zhong and J. Zhang and M. R. Beli\'c and Y. Zhang},
  title         = {{Resonant mode conversions and Rabi oscillations in a fractional Schr\"odinger equation}},
  journal       = {Opt. Express},
  volume        = {25},
  pages         = {32401},
  year          = {2017},
}

@article{Yao2018,
  author        = {X. Yao and X. Liu},
  title         = {{Solitons in the fractional Schr\"odinger equation with parity-time-symmetric lattice potential}},
  journal       = {Photonics Res.},
  volume        = {6},
  pages         = {875},
  year          = {2018},
}

@article{Faridi2021,
  author        = {W. A. Faridi and M. I. Asjad and A. Jhangeer},
  title         = {{The fractional analysis of fusion and fission processes in plasma physics}},
  journal       = {Phys. Scr.},
  volume        = {96},
  pages         = {104008},
  year          = {2021},
}

@article{Abdelwahed2022,
  author        = {H. Abdelwahed and E. El-Shewy and S. Alghanim and M. A. Abdelrahman},
  title         = {{On the physical fractional modulations on Langmuir plasma structures}},
  journal       = {Fractal Fract.},
  volume        = {6},
  pages         = {430},
  year          = {2022},
}

@article{Herrmann2008,
  author        = {R. Herrmann},
  title         = {{Gauge invariance in fractional field theories}},
  journal       = {Phys. Lett. A},
  volume        = {372},
  pages         = {5515},
  year          = {2008},
}

@article{Tarasov2014,
  author        = {V. E. Tarasov},
  title         = {{Fractional quantum field theory: From lattice to continuum}},
  journal       = {Adv. High Energy Phys.},
  volume        = {2014},
  pages         = {957863},
  year          = {2014},
}

@article{Calcagni2021,
  author        = {G. Calcagni},
  title         = {{Quantum scalar field theories with fractional operators}},
  journal       = {Class. Quantum Grav.},
  volume        = {38},
  pages         = {165006},
  year          = {2021},
}

@article{ElNabulsi2012,
  author        = {R. A. El-Nabulsi},
  title         = {{Gravitons in fractional action cosmology}},
  journal       = {Int. J. Theor. Phys.},
  volume        = {51},
  pages         = {3978},
  year          = {2012},
}

@article{ElNabulsi2013a,
  author        = {R. A. El-Nabulsi},
  title         = {{Fractional derivatives generalization of Einstein's field equations}},
  journal       = {Indian J. Phys.},
  volume        = {87},
  pages         = {195},
  year          = {2013},
}

@article{ElNabulsi2013b,
  author        = {R. A. El-Nabulsi},
  title         = {{Non-minimal coupling in fractional action cosmology}},
  journal       = {Indian J. Phys.},
  volume        = {87},
  pages         = {835},
  year          = {2013},
}

@article{ElNabulsi2015,
  author        = {R. A. El-Nabulsi},
  title         = {{Fractional action oscillating phantom cosmology with conformal coupling}},
  journal       = {Eur. Phys. J. Plus},
  volume        = {130},
  pages         = {102},
  year          = {2015},
}

@article{ElNabulsi2017a,
  author        = {R. A. El-Nabulsi},
  title         = {{Fractional action cosmology with variable order parameter}},
  journal       = {Int. J. Theor. Phys.},
  volume        = {56},
  pages         = {1159},
  year          = {2017},
}

@article{ElNabulsi2017b,
  author        = {R. A. El-Nabulsi},
  title         = {{Wormholes in fractional action cosmology}},
  journal       = {Can. J. Phys.},
  volume        = {95},
  pages         = {605},
  year          = {2017},
}

@article{Moniz2020,
  author        = {P. V. Moniz and S. Jalalzadeh},
  title         = {{From fractional quantum mechanics to quantum cosmology: An overture}},
  journal       = {Mathematics},
  volume        = {8},
  pages         = {313},
  year          = {2020},
}

@article{Jalalzadeh2021,
  author        = {S. Jalalzadeh and F. Rodrigues da Silva and P. V. Moniz},
  title         = {{Prospecting black hole thermodynamics with fractional quantum mechanics}},
  journal       = {Eur. Phys. J. C},
  volume        = {81},
  pages         = {632},
  year          = {2021},
}

@article{ElNabulsi2021,
  author        = {R. A. El-Nabulsi and A. K. Golmankhaneh},
  title         = {{On fractional and fractal Einstein's field equations}},
  journal       = {Mod. Phys. Lett. A},
  volume        = {36},
  pages         = {2150030},
  year          = {2021},
}

@article{Landim2021,
  author        = {R. G. Landim},
  title         = {{Fractional dark energy}},
  journal       = {Phys. Rev. D},
  volume        = {103},
  pages         = {083511},
  year          = {2021},
}

@article{Rasouli2022,
  author        = {S. M. M. Rasouli and E. W. de Oliveira Costa and P. Moniz and S. Jalalzadeh},
  title         = {{Inflation and fractional quantum cosmology}},
  journal       = {Fractal Fract.},
  volume        = {6},
  pages         = {655},
  year          = {2022},
}

@article{Jalalzadeh2022,
  author        = {S. Jalalzadeh and E. W. Oliveira Costa and P. V. Moniz},
  title         = {{de Sitter fractional quantum cosmology}},
  journal       = {Phys. Rev. D},
  volume        = {105},
  pages         = {L121901},
  year          = {2022},
}

@article{Micolta2023,
  author        = {B. Micolta-Riascos and A. D. Millano and G. Leon and C. Erices and A. Paliathanasis},
  title         = {{Revisiting fractional cosmology}},
  journal       = {Fractal Fract.},
  volume        = {7},
  pages         = {149},
  year          = {2023},
}

@article{Costa2023,
  author        = {E. W. de Oliveira Costa and R. Jalalzadeh and P. F. da Silva J\'unior and S. M. M. Rasouli and S. Jalalzadeh},
  title         = {{Estimated age of the universe in fractional cosmology}},
  journal       = {Fractal Fract.},
  volume        = {7},
  pages         = {854},
  year          = {2023},
}

@article{Rasouli2024,
  author        = {S. M. M. Rasouli and S. Cheraghchi and P. Moniz},
  title         = {{Fractional scalar field cosmology}},
  journal       = {Fractal Fract.},
  volume        = {8},
  pages         = {281},
  year          = {2024},
}

@article{Trivedi2024,
  author        = {O. Trivedi and A. Bidlan and P. Moniz},
  title         = {{Fractional holographic dark energy}},
  journal       = {Phys. Lett. B},
  volume        = {858},
  pages         = {139074},
  year          = {2024},
}

@article{daSilva2025,
  author        = {P. F. da Silva J\'unior and S. Jalalzadeh and H. Moradpour},
  title         = {{Fractional entropy of the Brown--Kucha\v{r} dust in fractional anti-de Sitter quantum gravity}},
  journal       = {Class. Quantum Grav.},
  volume        = {42},
  pages         = {065020},
  year          = {2025},
}

@article{Canedo2025,
  author        = {D. L. Canedo and P. Moniz and G. Oliveira-Neto},
  title         = {{Quantum creation of a Friedmann--Robertson--Walker universe: Riesz fractional derivative applied}},
  journal       = {Fractal Fract.},
  volume        = {9},
  pages         = {349},
  year          = {2025},
}

@article{Jalalzadeh2025,
  author        = {S. Jalalzadeh and H. Moradpour and G. R. Jafari and P. V. Moniz},
  title         = {{Fractional Schwarzschild--Tangherlini black hole with a fractal event horizon}},
  journal       = {Class. Quantum Grav.},
  volume        = {42},
  pages         = {145004},
  year          = {2025},
}

@article{Liu2023,
  author        = {S. Liu and Y. Zhang and B. A. Malomed and E. Karimi},
  title         = {{Experimental realisations of the fractional Schr\"odinger equation in the temporal domain}},
  journal       = {Nat. Commun.},
  volume        = {14},
  pages         = {222},
  year          = {2023},
}

@article{DESI2025,
  author        = {W. Elbers and others},
  collaboration = {DESI},
  title         = {{Constraints on neutrino physics from DESI DR2 BAO and DR1 full shape}},
  journal       = {Phys. Rev. D},
  volume        = {112},
  pages         = {083513},
  year          = {2025},
}

@article{Aydiner2023,
  author        = {E. Aydiner},
  title         = {{Anomalous cyclic in the neutrino oscillations}},
  journal       = {Sci. Rep.},
  volume        = {13},
  pages         = {12651},
  year          = {2023},
}

@misc{Bao2026,
  author        = {Y. Bao and A. Addazi and S. Zha},
  title         = {{Mathematical anatomy of neutrino decoherence in red turbulence: A fractional calculus approach}},
  eprint        = {2601.20313},
  archiveprefix = {arXiv},
  year          = {2026},
}

@misc{Wang2018,
  author        = {T. Wang},
  title         = {{Fractional relativity}},
  eprint        = {1810.01249},
  archiveprefix = {arXiv},
  year          = {2018},
}

@article{AmelinoCamelia2011,
  author        = {G. Amelino-Camelia and L. Freidel and J. Kowalski-Glikman and L. Smolin},
  title         = {{Principle of relative locality}},
  journal       = {Phys. Rev. D},
  volume        = {84},
  pages         = {084010},
  year          = {2011},
}

@article{BilenkyPetcov1987,
  author        = {S. M. Bilenky and S. T. Petcov},
  title         = {{Massive neutrinos and neutrino oscillations}},
  journal       = {Rev. Mod. Phys.},
  volume        = {59},
  pages         = {671},
  year          = {1987},
}

@article{Salpeter1952,
  author        = {E. E. Salpeter},
  title         = {{Mass corrections to the fine structure of hydrogen-like atoms}},
  journal       = {Phys. Rev.},
  volume        = {87},
  pages         = {328},
  year          = {1952},
}

@article{Bilenky1980,
  author        = {S. M. Bilenky and J. Hosek and S. T. Petcov},
  title         = {{On the oscillations of neutrinos with Dirac and Majorana masses}},
  journal       = {Phys. Lett. B},
  volume        = {94},
  pages         = {495},
  year          = {1980},
}

@article{Hirata1987,
  author        = {K. Hirata and others},
  title         = {{Observation of a neutrino burst from the supernova SN1987A}},
  journal       = {Phys. Rev. Lett.},
  volume        = {58},
  pages         = {1490},
  year          = {1987},
}

@article{Bionta1987,
  author        = {R. M. Bionta and others},
  title         = {{Observation of a neutrino burst in coincidence with supernova 1987A in the Large Magellanic Cloud}},
  journal       = {Phys. Rev. Lett.},
  volume        = {58},
  pages         = {1494},
  year          = {1987},
}

@article{Longo1987,
  author        = {M. J. Longo},
  title         = {{Tests of relativity from SN1987A}},
  journal       = {Phys. Rev. D},
  volume        = {36},
  pages         = {3276},
  year          = {1987},
}

@article{MINOS2015,
  author        = {P. Adamson and others},
  collaboration = {MINOS},
  title         = {{Precision measurement of the speed of propagation of neutrinos using the MINOS detectors}},
  journal       = {Phys. Rev. D},
  volume        = {92},
  pages         = {052005},
  year          = {2015},
}

@misc{DUNE2020,
  author        = {B. Abi and others},
  collaboration = {DUNE},
  title         = {{Deep Underground Neutrino Experiment (DUNE) Far Detector Technical Design Report, Volume II: DUNE Physics}},
  eprint        = {2002.03005},
  archiveprefix = {arXiv},
  year          = {2020},
}

@article{DayaBay2023,
  author        = {F. P. An and others},
  collaboration = {Daya Bay},
  title         = {{Precision measurement of reactor antineutrino oscillation at kilometer-scale baselines by Daya Bay}},
  journal       = {Phys. Rev. Lett.},
  volume        = {130},
  pages         = {161802},
  year          = {2023},
}

@article{T2K2025,
  author        = {K. Abe and others},
  collaboration = {T2K},
  title         = {{Results from the T2K experiment on neutrino mixing including a new far detector $\mu$-like sample}},
  journal       = {Phys. Rev. Lett.},
  volume        = {135},
  pages         = {261801},
  year          = {2025},
}

@article{NOvA2025,
  author        = {S. Abubakar and others},
  collaboration = {NOvA},
  title         = {{Precision measurement of neutrino oscillation parameters with 10 years of data from the NOvA experiment}},
  journal       = {Phys. Rev. Lett.},
  volume        = {136},
  pages         = {011802},
  year          = {2026},
}

@article{IceCube2025,
  author        = {R. Abbasi and others},
  collaboration = {IceCube},
  title         = {{Measurement of atmospheric neutrino oscillation parameters using convolutional neural networks with 9.3 years of data in IceCube DeepCore}},
  journal       = {Phys. Rev. Lett.},
  volume        = {134},
  pages         = {091801},
  year          = {2025},
}

@article{Mehta2009,
  author        = {P. Mehta},
  title         = {{Topological phase in two flavor neutrino oscillations}},
  journal       = {Phys. Rev. D},
  volume        = {79},
  pages         = {096013},
  year          = {2009},
}

@article{Formaggio2016,
  author        = {J. A. Formaggio and D. I. Kaiser and M. M. Murskyj and T. E. Weiss},
  title         = {{Violation of the Leggett-Garg inequality in neutrino oscillations}},
  journal       = {Phys. Rev. Lett.},
  volume        = {117},
  pages         = {050402},
  year          = {2016},
}

@article{Duan2010,
  author        = {H. Duan and G. M. Fuller and Y.-Z. Qian},
  title         = {{Collective neutrino oscillations}},
  journal       = {Annu. Rev. Nucl. Part. Sci.},
  volume        = {60},
  pages         = {569},
  year          = {2010},
}

@article{Rasouli2021,
  author        = {S. M. M. Rasouli and S. Jalalzadeh and P. V. Moniz},
  title         = {{Broadening quantum cosmology with a fractional whirl}},
  journal       = {Mod. Phys. Lett. A},
  volume        = {36},
  pages         = {2140005},
  year          = {2021},
}

@article{Bidlan2025,
  author        = {A. Bidlan and P. Moniz and O. Trivedi},
  title         = {{Reconstructing fractional holographic dark energy with scalar and gauge fields}},
  journal       = {Eur. Phys. J. C},
  volume        = {85},
  pages         = {520},
  year          = {2025},
}

@article{Rasouli2026,
  author        = {S. M. M. Rasouli and J. Marto and D. A. V. Oliveira and P. Moniz},
  title         = {{Gravitational foundations and exact solutions in $n$-dimensional fractional cosmology}},
  journal       = {Class. Quantum Grav.},
  volume        = {43},
  pages         = {115017},
  year          = {2026},
}

\end{document}